\documentclass[conference]{IEEEtran}
\IEEEoverridecommandlockouts

\usepackage{cite}
\usepackage{amsmath,amssymb,amsfonts}
\usepackage{algorithmic}
\usepackage{graphicx}
\usepackage{textcomp}
\usepackage{xcolor}
\usepackage{multirow}
\usepackage{booktabs}
\usepackage{array}
\usepackage{amsmath, amssymb, amsfonts}
\usepackage{graphicx}

\usepackage{makecell}
\usepackage{pifont}
\usepackage{comment}
\newcommand{\cmark}{\ding{51}}
\newcommand{\xmark}{\ding{55}}

\def\BibTeX{{\rm B\kern-.05em{\sc i\kern-.025em b}\kern-.08em
    T\kern-.1667em\lower.7ex\hbox{E}\kern-.125emX}}
\begin{document}

\title{SynerFuseCT: Synergistic Fusion of Vision Foundation Model and CNN for Osteoporosis Classification in HR-pQCT 

\thanks{This work is supported by the National Institutes of Health (NIH/NIAMS P30 AR072581 and LRP1L30DK130133-0). Mohseu Rashid Subah held an AAUW International Fellowship during the course of this project.}

\thanks{\textsuperscript{*}These authors contributed equally to this work.}
}

\author{\IEEEauthorblockN{Mohseu Rashid Subah\textsuperscript{*}}
\IEEEauthorblockA{\textit{Weldon School of Biomedical Engineering} \\
\textit{Purdue University}\\
West Lafayette, IN, USA \\
msubah@purdue.edu}
\and
\IEEEauthorblockN{Aarya Sontakke\textsuperscript{*}}
\IEEEauthorblockA{\textit{College of Science} \\
\textit{Purdue University}\\
West Lafayette, IN, USA\\
asontakk@iu.edu}
\and
\IEEEauthorblockN{Farhan Sadik}
\IEEEauthorblockA{\textit{Weldon School of Biomedical Engineering} \\
\textit{Purdue University}\\
West Lafayette, IN, USA \\
fsadik@purdue.edu}
\and
\IEEEauthorblockN{Stuart J. Warden}
\IEEEauthorblockA{\textit{School of Health \& Human Sciences} \\
\textit{Indiana University}\\
Indianapolis, IN, USA \\
stwarden@iu.edu}
\and
\IEEEauthorblockN{Rachel K. Surowiec}
\IEEEauthorblockA{\textit{Weldon School of Biomedical Engineering} \\
\textit{Purdue University}\\
West Lafayette, IN, USA \\
rsurowie@purdue.edu}
}

\maketitle

\begin{abstract}
High-resolution peripheral quantitative computed tomography (HR-pQCT) allows in vivo visualization and quantitative characterization of bone microarchitecture, providing imaging biomarkers for osteoporosis classification. However, existing approaches to automate osteoporosis classification from HR-pQCT rely predominantly on classical machine learning pipelines that depend on hand-crafted feature extraction, which may inadequately represent the complex patterns associated with osteoporosis. Furthermore, a high-resolution modality such as HR-pQCT demands joint reasoning over fine-grained local structure within the trabecular bone and broader global context from the surrounding bones that single-paradigm supervised models capture only partially. To exploit complementary inductive biases and spatial representations, we propose SynerFuseCT, a synergistic fusion framework that integrates a pretrained transformer-based vision foundation model with a convolutional neural network, jointly capturing global context and local features for automated osteoporosis classification from HR-pQCT images. Specifically, we employ DINOv2 encoder as a global semantic context extractor and ResNet-18 as a local neighborhood context extractor, and fuse the two representations through a bidirectional cross-attention module. We further employ a consensus-divergence consistency regularization that encourages agreement between the DINOv2 and ResNet-18 predictions, guiding the final classification. Across four anatomical sites, SynerFuseCT consistently outperformed both standalone branches, achieving mean AUPRCs of 0.864 and 0.879 at the slice and patient levels, respectively. Qualitative attention and Grad-CAM analyses further revealed complementary fine- and coarse-scale spatial activation patterns. Overall, these results show that fusing foundation and conventional models through bidirectional cross-attention produces richer contextual representations, potentially offering a practical strategy for adapting vision foundation models to specialized medical imaging modalities.
\end{abstract}


\section{Introduction}

Despite being the most prevalent bone disease in the world, osteoporosis often remains undiagnosed until a fragility fracture occurs \cite{LeBoff2022}. Globally, an estimated 500 million people suffer from the disease \cite{Kanis2008}, and timely diagnosis is crucial to avoid long-term physical impairment and socioeconomic burden \cite{Johnell2006}. Clinically, osteoporosis is diagnosed by evaluating the total hip, lumbar spine, or femoral neck areal bone mineral density (aBMD) using dual energy X-ray absorptiometry (DXA) \cite{LeBoff2022}, which provides a 2D projection without microstructural details. High-resolution peripheral quantitative computed tomography (HR-pQCT) complements DXA by providing true volumetric BMD along with osteoporosis-relevant microarchitectural and geometric features \cite{Choksi2018}. With minimal radiation ($\leq$5 $\mu$Sv) and high spatial resolution (nominal isotropic voxel size $\leq60.7$ $\mu$m), HR-pQCT enables detailed characterization of bone microstructure and surrounding soft-tissue distribution at peripheral sites such as the radius and tibia \cite{Fuller2015, Warden2025}. Because osteoporosis is fundamentally a disease of bone structural deterioration, automating quantitative HR-pQCT assessment could accelerate clinical workflows and enable earlier identification of elevated fracture risk.

Prior studies have investigated the efficacy of HR-pQCT in identifying osteoporotic groups from healthy controls with a focus on standard HR-pQCT structural, density, and mechanical parameters \cite{Okazaki2016, Cheng2024, Agarwal2024}. Machine learning (ML) methods have been applied to multiple imaging modalities for automated osteoporosis and fracture classification~\cite{Shen2026}. Bilecik et al.~\cite{Bilecik2026} utilized DXA-derived BMD features to differentiate normal, osteopenic, and osteoporotic subjects with ML-based classifiers. Lu et al.~\cite{Lu2023} exploited 3D texture features derived from HR-pQCT for ML-based binary fracture classification. Subah et al.~\cite{Subah2026} leveraged radiomic features derived from HR-pQCT images to investigate the contributions of different bone and soft-tissue compartments, such as the muscle, toward automated osteoporosis diagnosis at the distal tibia. However, these frameworks rely on extensive preprocessing pipelines involving multi-region segmentation and handcrafted feature extraction, potentially limiting their ease of implementation and generalizability to different anatomical sites.

Deep learning based techniques such as convolutional neural networks (CNNs) have been used extensively to develop end-to-end models for binary \cite{2_Yamamoto2020, 40_Sukegawa2022} or multi-class osteoporosis classification \cite{1_Zhang2024, 8_Lee2026, 42_Jang2020}. The majority of these studies explore opportunistic osteoporosis screening from standard imaging modalities such as chest \cite{42_Jang2020}, hip \cite{2_Yamamoto2020}, metacarpal \cite{8_Lee2026}, or panoramic X-rays \cite{40_Sukegawa2022}, and quantitative CT (QCT) \cite{1_Zhang2024}, underscoring the effectiveness of CNN models in automatic, low-cost osteoporosis diagnosis from different imaging modalities. Gradient-weighted class activation mapping (Grad-CAM) \cite{Selvaraju2017} is used to visualize which regions of the input image contributed to the final predictions for interpretability and explainability \cite{8_Lee2026, 40_Sukegawa2022, 42_Jang2020}.

However, CNNs with their local receptive fields cannot effectively capture the global context within an image \cite{Shamshad2023}. This limitation has been alleviated by the introduction of the Vision Transformer (ViT), which employs self-attention over image patches to model long-range dependencies and capture global contextual information \cite{dosovitskiy2021an, Shamshad2023}. As such, ViTs have become widely adopted as backbones for self-supervised foundation models, such as DINOv1~\cite{caron2021emerging} and DINOv2~\cite{Oquab2024dinov2}, demonstrating strong performance on natural images and promising transferability to medical imaging tasks~\cite{Huix2024}. However, HR-pQCT presents a distinct paradigm: its high resolution resolves fine-grained microstructural changes while preserving global structures such as cortical morphology across the entire bone. Modeling it well, therefore, requires representations that capture both. This motivates a synergistic integration of the strong locality and inductive biases of CNNs with the global representation capabilities of ViTs.

We propose SynerFuseCT, an end-to-end framework that unifies DINOv2 and a ResNet-18 backbone through bidirectional cross-attention and consistency regularization, combining the global representations of ViT-based foundation models with the locality-aware features of CNNs for automated osteoporosis classification from HR-pQCT. Furthermore, we enhance model interpretability by qualitatively analyzing complementary CNN and ViT representations using Grad-CAM~\cite{Selvaraju2017} and attention maps~\cite{abnar-zuidema-2020}. Our main contributions are summarized as follows:

\begin{enumerate}
    \item We compile and process an HR-pQCT dataset of 160 subjects across four standard acquisition sites, yielding 103,656 2D images from 617 3D volumes for binary osteoporosis classification.    
    \item We design a hybrid model comprising a global semantic context extractor (GSCE) and a local neighborhood context extractor (LNCE). GSCE uses LoRA-finetuned DINOv2 to capture global context, while LNCE uses ImageNet-pretrained ResNet-18 to capture fine-grained local bone microarchitecture.    
    \item We propose a bidirectional cross-attention module (BCAM) that enables reciprocal feature exchange between both streams, producing a single integrated representation for classification.
    \item We adapt consensus-divergence consistency regularization (CDCR)~\cite{11094453}, originally introduced for segmentation, to encourage prediction agreement between the two auxiliary classification heads.
    \item We visualize Grad-CAM maps from the LNCE and attention maps from the GSCE to qualitatively assess each branch's sensitivity to local and global image context.
\end{enumerate}

In summary, this work presents a hybrid framework that integrates foundation and conventional models to jointly capture global and local representations for fully automated binary osteoporosis classification from HR-pQCT images.

\section{Related Works}

\begin{figure}[t]
    \centering
    \includegraphics[width=\columnwidth]{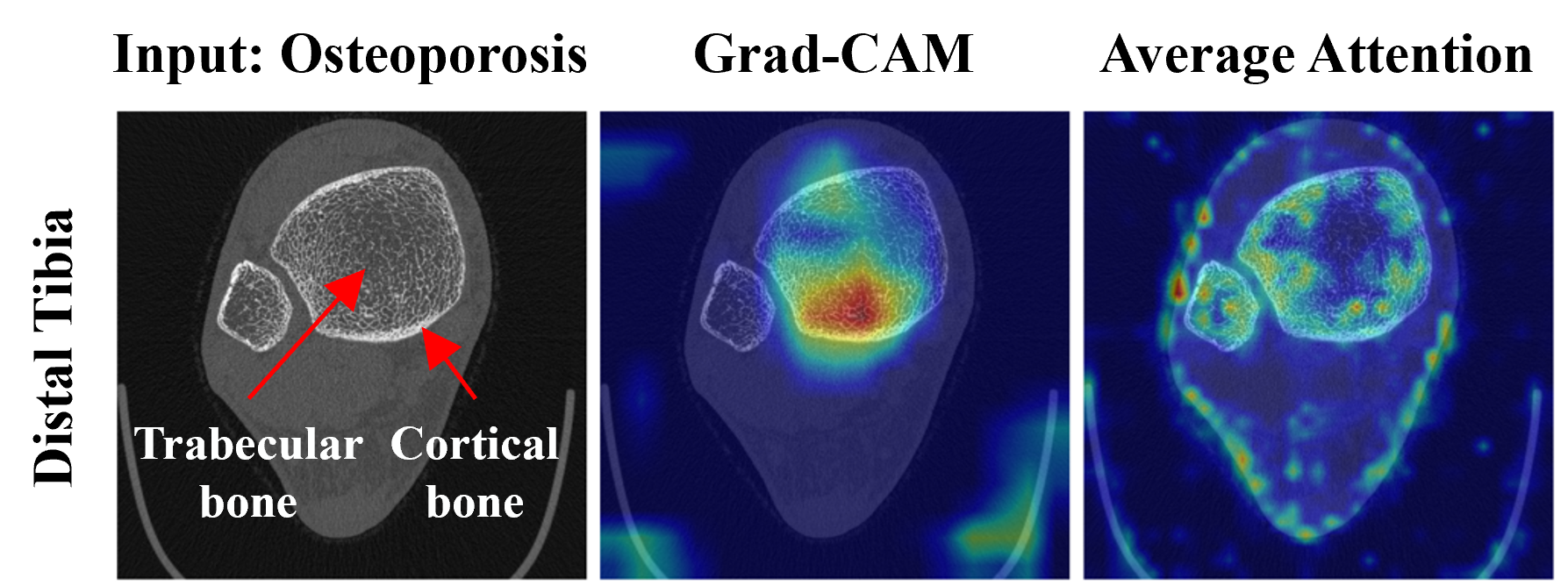}
    \caption{Representative comparison of model activations for a distal tibia osteoporosis case. Grad-CAM activation maps from ResNet-18 are shown alongside DINOv2 attention maps averaged across all heads of the final transformer layer.}
    \label{fig:visualize_example}
\end{figure}

ViTs are increasingly adopted as the leading architecture for osteoporosis classification, demonstrating superior classification performance over conventional CNNs, particularly when trained on sufficiently large datasets~\cite{Sarmadi2024, Huang2026}. Beyond standalone ViTs, recent studies have investigated multimodal and hybrid feature integration. Wang et al.~\cite{3_Wang2025} combined clinical variables with ViT representations and handcrafted radiomic features from lumbar MRI for logistic-regression-based osteoporosis classification. Muhammad et al.~\cite{Muhammad2025} integrated ViT, DenseNet, and a custom attention module through direct feature-level concatenation in knee X-ray images. While the fused model achieved strong performance on osteoporosis detection, the feature level representations were simply concatenated rather than explicitly modeled to interact.

More recently, self-supervised pretraining of ViTs has emerged as a powerful paradigm for mitigating data scarcity by learning general-purpose visual representations from large-scale unlabeled datasets. The large-scale pretraining allows better generalizability across domains and effective transfer of knowledge for downstream tasks with less labeled data \cite{Baharoon2023}. DINOv2 \cite{Oquab2024dinov2}, a task-agnostic vision foundation model pretrained on 142 million natural images, has demonstrated remarkable performance in medical image classification, including radiology benchmarks \cite{Baharoon2023}, mammography \cite{Huix2024}, and dermatology \cite{Mohan2025}. Kim et al. \cite{10_Kim2025} comprehensively evaluated the performance of several vision foundation models, including natural and medical domain pretrained models, and investigated different fine-tuning strategies such as linear probing \cite{Alain2016}, partial fine-tuning, and low-rank adaptation (LoRA) \cite{hu2022lora} modules for 3-class osteoporosis screening from chest X-ray images. Experimental results indicated that the DINOv2 model with LoRA had the best performance in osteoporosis classification and explainability, outperforming even in-domain medical foundation models. 

Despite DINOv2's demonstrated transferability to medical imaging, we find that when applied directly to HR-pQCT images, it attends diffusely across broad anatomical regions, whereas CNN-based Grad-CAM activations are more localized to fine-grained trabecular structures central to osteoporosis (Fig. \ref{fig:visualize_example}). This discrepancy suggests that the two architectures encode complementary global and local representations. However, naive feature concatenation does not explicitly promote such complementarity; the two branches may compete for discriminative features rather than interactively exploiting their respective representation strengths. To the best of our knowledge, the synergistic integration of vision foundation models and CNNs within an end-to-end framework for osteoporosis classification from HR-pQCT images remains unexplored. Several studies have combined foundation model-based representations with conventional CNNs for image classification to exploit their complementary properties~\cite{Chen2022, Nie2022, Santeramo2026, https://doi.org/10.48550/arxiv.2607.22068,https://doi.org/10.48550/arxiv.2507.19843 }. Motivated by the unique high-resolution spatial characteristics of HR-pQCT, we hypothesize that CNN representations are particularly suited to capturing localized trabecular microarchitectural deterioration associated with osteoporosis, whereas a pretrained vision foundation model such as DINOv2 provides complementary global anatomical context through its large-scale pretraining and long-range representation capacity~\cite{Matsoukas2022}. These properties motivate an explicit synergistic fusion mechanism that facilitates interaction between local and global representations, rather than relying on direct feature concatenation.

\section{Methodology}
\subsection{Study Population and Dataset}

The dataset used in this study was retrospectively collected from the Musculoskeletal Function, Imaging, and Testing Core (FIT Core) of the Indiana Center for Musculoskeletal Health (ICMH). Data was collected from 80 osteoporotic subjects (age: $66.80 \pm 7.17$ years, male: 29, female: 51) and 80 non-osteoporotic subjects (age: $63.78 \pm 6.55$ years, male: 22, female: 58) scanned between June 2020 and May 2022. All subjects provided written informed consent, and study procedures were approved by the Indiana University Institutional Review Board (IRB protocol number 1707550885, approval date 11/05/2025). Osteoporosis status was diagnosed with the lowest DXA T-score measured at three standard sites: femoral neck, total hip, or lumbar spine using a Norland Elite (Norland at Swissray, Fort Atkinson, WI) scanner, with an areal BMD T-score $\leq -2.5$ confirming osteoporosis \cite{Kanis2008}. HR-pQCT scans of both groups were collected using the manufacturer's standard in-vivo protocol with 168 slice stacks (images) and a voxel size of 60.7 µm using an XtremeCT II scanner (Scanco Medical AG, Br\"uttisellen, Switzerland). Scans were acquired at four standard anatomical sites: 30\% and 7.3\% of bone length proximal to the tibia reference line (diaphyseal and distal tibia), and 30\% and 4\% of bone length proximal to the radius reference line (diaphyseal and distal radius) \cite{Warden2021}. Scans with a visual grading score (VGS) $\geq 3$ were excluded from analysis due to motion artifacts \cite{Sode2011}. The remaining scans were divided into training (60\%), validation (20\%), and test sets (20\%) at the subject level to prevent data leakage. The total number of scans and corresponding 2D images for all splits for the four anatomical sites are presented in Table \ref{table: dataset}.

\begin{table}[t]
    \centering
    \caption{Dataset split summary for each anatomical site. Each entry reports the number of subjects / slices.}
    \label{table: dataset}
    \small
    \setlength{\tabcolsep}{6pt}
    \resizebox{\columnwidth}{!}{%
    \begin{tabular}{llccc}
        \toprule
        \textbf{Site} & \textbf{Group} & \textbf{Train} &
        \textbf{Validation} & \textbf{Test} \\
        \midrule
        \multirow{2}{*}{\makecell[l]{Distal\\Radius}}
        & Osteoporosis & 46 / 7,728 & 15 / 2,520 & 15 / 2,520 \\
        & Control      & 45 / 7,560 & 15 / 2,520 & 15 / 2,520 \\
        \midrule
        \multirow{2}{*}{\makecell[l]{Diaphyseal\\Radius}}
        & Osteoporosis & 49 / 8,232 & 15 / 2,520 & 15 / 2,520 \\
        & Control      & 48 / 8,064 & 15 / 2,520 & 15 / 2,520 \\
        \midrule
        \multirow{2}{*}{\makecell[l]{Distal\\Tibia}}
        & Osteoporosis & 49 / 8,232 & 15 / 2,520 & 15 / 2,520 \\
        & Control      & 49 / 8,232 & 15 / 2,520 & 15 / 2,520 \\
        \midrule
        \multirow{2}{*}{\makecell[l]{Diaphyseal\\Tibia}}
        & Osteoporosis & 44 / 7,392 & 15 / 2,520 & 15 / 2,520 \\
        & Control      & 47 / 7,896 & 15 / 2,520 & 15 / 2,520 \\
        \bottomrule
    \end{tabular}
    }
\end{table}
\subsection{Data Preprocessing}
\begin{figure*}[t]
    \centering
    \includegraphics[width=\textwidth]{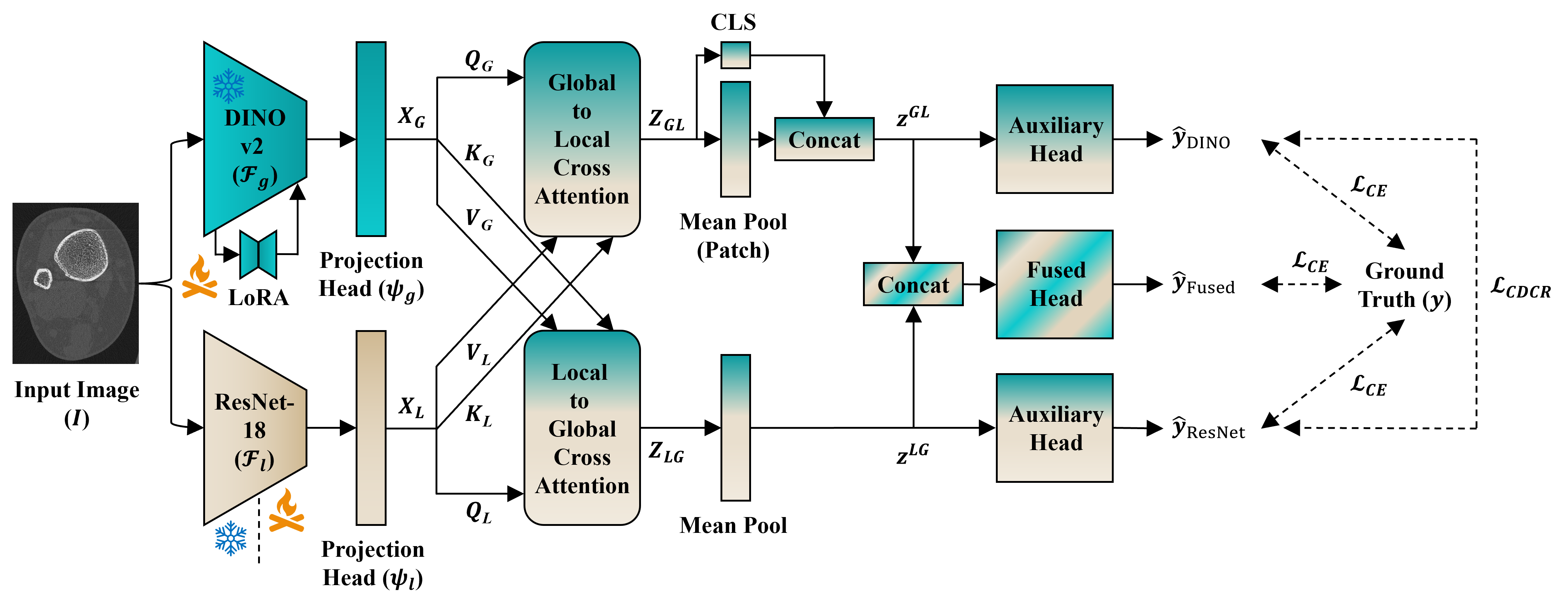}
    \caption{Overview of the proposed SynerFuseCT architecture. The framework comprises a global semantic context extractor (GSCE), implemented using a DINOv2 vision foundation backbone fine-tuned with LoRA, and a local neighborhood context extractor (LNCE), implemented using a ResNet-18 encoder with its final stage fine-tuned. Bidirectional cross-attention facilitates complementary feature exchange: local queries attend to global keys and values, while global queries attend to local keys and values. The LNCE features are mean-pooled, whereas the GSCE patch tokens are mean-pooled and concatenated with the \texttt{[CLS]} token. The resulting global and local representations are processed by branch-specific auxiliary heads and a fused classification head to produce the final prediction.}
    \label{fig:architecture}
\end{figure*}
168 2D grayscale images from each volumetric HR-pQCT scan were extracted and cropped to a size of $1600 \times 1600$ pixels from the center to reduce the amount of background pixels within the image. The cropped image intensities were clipped to the $1^{\mathrm{st}}$ and $99.9^{\mathrm{th}}$ percentiles to remove extreme outliers caused by metal or scanner artifacts. The clipped image intensities were normalized to a range of [0, 1], and the resulting grayscale image was replicated across three channels to match the input requirements of the pretrained models. The 3-channel image was resized to $518 \times 518$ pixels using bicubic interpolation to preserve image quality. The images from the training set further underwent multiple augmentation operations, such as random horizontal and vertical flips, random rotation, and random resized crop. Finally, the images were normalized using the ImageNet channel-wise mean and standard deviation \cite{Olga2015}, ensuring compatibility with the ImageNet-pretrained ResNet-18 and DINOv2 backbones and facilitating effective transfer learning.

\subsection{Model Architecture}
\subsubsection{Global Semantic Context Extractor (GSCE)} 
An overview of the proposed architecture is presented in Fig.~\ref{fig:architecture}. We incorporate a self-supervised pretrained DINOv2 model with a ViT-Small backbone and a patch size of 14 (VIT-S/14) to extract the global semantic features learned through self-attention. The input image $I\in \mathbb{R}^{3\times518\times518}$ is converted into 1369 non-overlapping patches, each with shape $3\times14\times14$. The patches are flattened into a 588-dimensional (D) vector, which is linearly projected to a 384D embedding. With a learnable prepended CLS token, we get an embedded tensor of shape $1370\times384$. These are passed through 12 transformer encoder blocks of DINOv2 ($\mathcal{F}_g$) consisting of layer normalization layers, multi-head attention modules with 6 heads, and multilayer perceptron (MLP) layers. To fine-tune the frozen transformer backbone efficiently with domain specific images, LoRA modules with rank 4 and alpha 8 are injected into the query, key, and value (qkv) layers of the pretrained ViT model, resulting in only 0.34\% of the parameters of the GSCE being learnable~\cite{10635887}. The output of the ViT backbone is a tensor of shape $1370\times384$, which contains the global aggregated context from the input HR-pQCT images.

\subsubsection{Local Neighborhood Context Extractor (LNCE)}
A ResNet-18 model pretrained on the ImageNet-1k dataset is used as a local feature extractor. The initial layers of the ResNet-18 model are kept frozen, while the last stage is fine-tuned with HR-pQCT images. The input image, $I \in \mathbb{R}^{3\times518\times518}$ is passed through the ResNet encoder, $\mathcal{F}_l$ which outputs a feature map of shape $512\times17\times17$. The features are flattened and reshaped to generate spatial tokens of shape $289\times512$, which capture the local structural information from HR-pQCT images.

\subsubsection{Bidirectional Cross-Attention Module (BCAM)}
\begin{figure}[htbp]
    \centering
    \includegraphics[width=0.8\columnwidth]{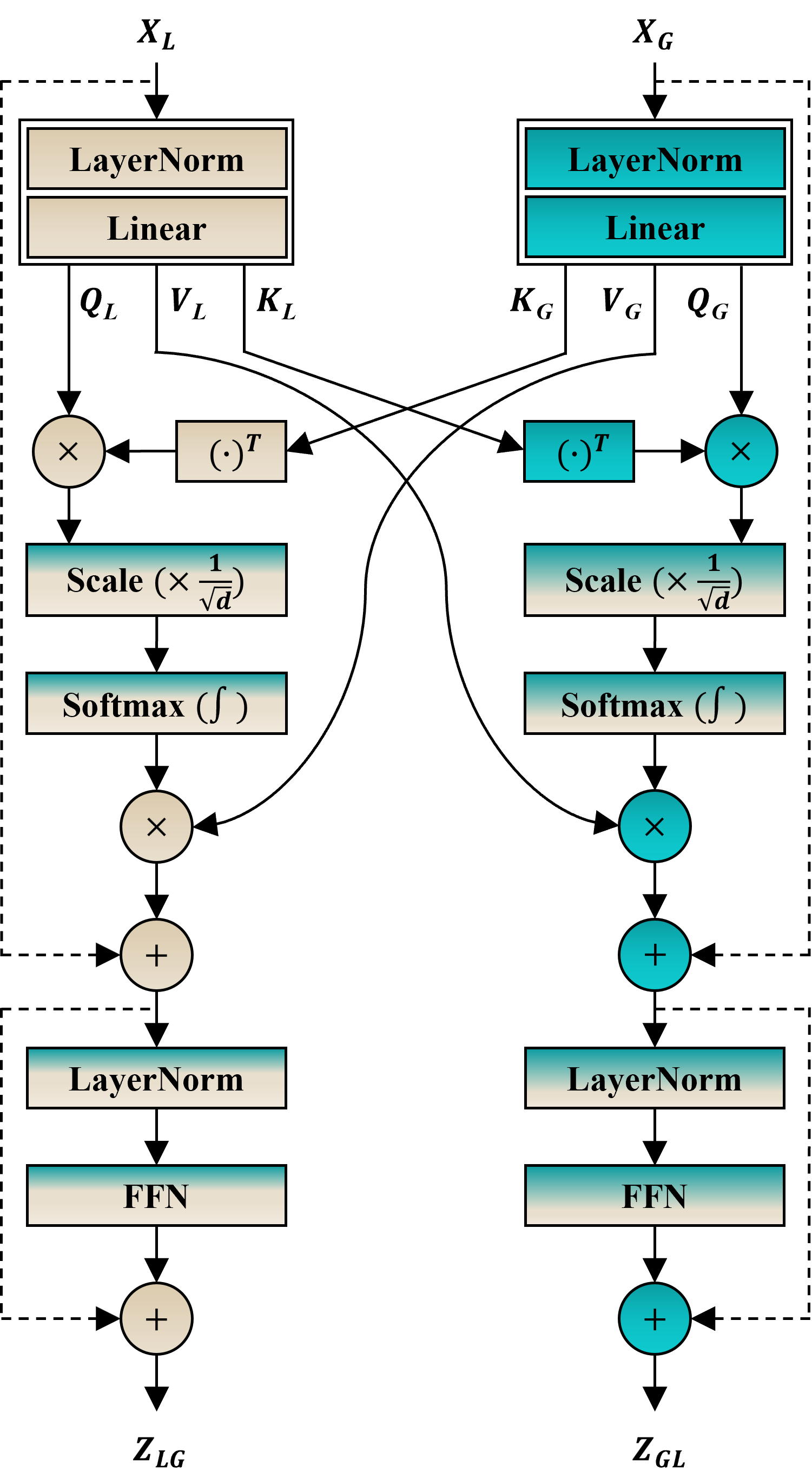}
    \caption{Detailed architecture of the bidirectional cross-attention module (BCAM). In each direction, queries from one branch attend to keys and values from the complementary branch. Each cross-attention operation is followed by layer normalization and a feed-forward network comprising two linear layers, GELU activation, and dropout. Residual connections are incorporated to improve gradient flow and stabilize optimization.}
    \label{fig:cross_attention}
\end{figure}

DINOv2 features $\mathcal{F}_g (I)$ are projected through a linear projection $\psi_g (.)$ to generate 256D embedding vectors for each of the 1370 tokens. ResNet-18 features are projected to a similar 256D space to generate 289 spatial ResNet-18 tokens using another projection layer $\psi_l (.)$. The projection heads comprise linear layers followed by LayerNorm to stabilize feature distributions and mitigate overfitting~\cite{3524938.3525913}. The ResNet-18 tokens, which encode local spatial information, and the DINOv2 tokens, which capture global semantic context, are subsequently processed by a bidirectional cross-attention module (BCAM)~\cite{9157752, 10.1145/3777577.3777655, hiller2024perceiving}, enabling reciprocal information exchange between the two streams. A detailed illustration of the BCAM framework is provided in Fig.~\ref{fig:cross_attention}.

Given a DINOv2 projected tensor $X_{G} = \psi_g (\mathcal{F}_g (I)) \in \mathbb{R}^{B \times 1370 \times 256}$ and a projected tensor from ResNet-18 $X_{L} = \psi_l (\mathcal{F}_l (I))   \in \mathbb{R}^{B \times 289 \times 256}$, the query ($Q$), key ($K$), and value ($V$) metrics are computed using learnable weight matrices ($\mathrm{W}$). Specifically, in BCAM, keys and values from alternating branches are combined with the corresponding queries to compute cross-attention. Queries from the LNCE branch ($Q_{L}$) attend to keys and values derived from the GSCE ($K_{G}, V_{G})$ which are computed as

\begin{equation}
Q_{L} = X_{L} W_Q^{L}; K_{G} = X_{G} W_K^{G}; V_{G} = X_{G} W_V^{G} 
\end{equation}
where $Q_{L} \in \mathbb{R}^{B \times 289 \times 256}$, and $K_{G}, V_{G} \in \mathbb{R}^{B \times 1370 \times 256}$.

Similarly, Queries from the GSCE branch ($Q_{G}$) attend to keys and values derived from the LNCE branch ($K_{L}, V_{L})$ which are computed as
\begin{equation}
Q_{G} = X_{G} W_Q^{G}; K_{L} = X_{L} W_K^{L}; V_{L} = X_{L} W_V^{L}
\end{equation}
where $Q_{G} \in \mathbb{R}^{B \times 1370 \times 256}$, and $K_{L}, V_{L} \in \mathbb{R}^{B \times 289 \times 256}$.

\textbf{Local-to-global Cross-attention} Local-to-global cross-attention uses $Q_{L}$ from the LNCE branch as queries and $K_{G}$, $V_{G}$ from the GSCE branch as keys and values, respectively. The resulting representation, $Z_{LG}=\mathrm{Attention}(Q_{L},K_{G},V_{G})\in\mathbb{R}^{B\times289\times256}$, is computed as

\begin{equation} 
\mathrm{Attention}(Q_{L},K_{G}, V_{G}) = \mathrm{softmax} \left( \frac{Q_{L} K_{G}^\top}{\sqrt{d}} \right) V_{G},
\end{equation}
where $d$ is the length of the embedding dimension. For notational simplicity, the formulation presents single-head attention, whereas the implementation employs multi-head attention. Intuitively, $Z_{LG}$ denotes the local-to-global representation obtained by concatenating the four attention heads. Each of the 289 ResNet-18 query tokens attends to all 1370 DINOv2 tokens through learned attention weights. The feature representations are mean-pooled across the token (289) dimension, leading to $\mathbf{z}^{LG} \in \mathbb{R}^{B \times 256}$.

\textbf{Global-to-local Cross-attention} Similarly, for the global-to-local cross attention we utilize queris $Q_{G}$ from GSCE branch and keys, values $K_L, V_L$ from LNCE branch, and $Z_{GL} = \mathrm{Attention}(Q_G,K_L,V_L) \in \mathcal{R}^{B \times 1370 \times 256}$ is similarly calculated as 

\begin{equation}
\mathrm{Attention}(Q_G,K_L,V_L)
=
\mathrm{softmax}
\left(
\frac{Q_G K_L^\top}{\sqrt{d}}
\right)
V_L,
\end{equation}
where $d$ denotes the embedding dimensionality. Intuitively, $Z_{\mathrm{GL}}$ represents the global-to-local features obtained by concatenating the outputs of the four attention heads. In this direction, each of the 1,370 DINOv2 query tokens attends to all 289 ResNet-18 tokens through learned attention weights.  

The final representation $Z_{GL}$ comprises a prepended classification $\mathrm{CLS}$ token and the remaining patch tokens. We mean-pool the patch tokens along the token dimension and concatenate the resulting representation with the $\mathrm{CLS}$ token, as follows:

\begin{equation}
\begin{aligned}
\mathbf{z}^{GL}
&=
\mathrm{Concat}\Big(
    Z_{GL}[:,0,:], \\
&\qquad\qquad
    \mathrm{Mean}\big(
        Z_{GL}[:,1:,:],
        \mathrm{dim}=1
    \big)
\Big) \\
&\in \mathbb{R}^{B \times 512}.
\end{aligned}
\end{equation}
Finally, the local-to-global and global-to-local representations are concatenated as $[\mathbf{z}^{LG},\mathbf{z}^{GL}]\in\mathbb{R}^{B\times768}$ to form the fused representation. However, the individual representations are additionally retained as auxiliary heads.

\subsubsection{Loss Functions}
We apply supervised cross-entropy losses between the ground-truth labels $y$ and the class probabilities predicted by the fused and auxiliary heads. Additionally, we adapt a consensus divergence consistency regularization $(\mathcal{L}_{CDCR})$~\cite{11094453} to encourage agreement between the predictions of the two auxiliary classification heads.

\textbf{Cross-entropy Loss} The fused representation and the two auxiliary (DINOv2 and ResNet) representations
are each passed through a dedicated classification head consisting of layer
normalization, dropout with rate $0.7$, and a linear layer
that produces the predicted class distributions $\mathrm{\mathbf{\hat{y}}}_{\text{Fused}}$,
$\mathrm{\mathbf{\hat{y}}}_{\text{DINO}}$, and $\mathrm{\mathbf{\hat{y}}}_{\text{ResNet}}$. Cross-entropy
losses are then computed between each set of predictions and the ground-truth
labels, as formulated below:

\begin{equation}
\begin{aligned}
\mathbf{\hat{y}}_m &= \mathrm{Linear}\big(\mathrm{Dropout}(\mathrm{LayerNorm}
    (\mathbf{z}^{k}))), \\
\mathcal{L}_{\mathrm{CE}}^{m} &= -\frac{1}{N}\sum_{i=1}^{N}\sum_{c=1}^{C}
y_{i,c}\,\log\big(\mathrm{softmax}(\hat{y}_m)_{(i,c)}\big), \\
&\quad\; m,k \in \{(\text{Fused}, [GL, LG]),\, (\text{DINO}, GL),\, (\text{ResNet}, LG)\}
\end{aligned}
\end{equation}
\noindent where $\mathbf{\hat{y}}_m$ denotes the predicted probablities of corresponding branches,
$N$ is the number of samples, $C$ the number of classes, and $y_{i,c}$ the
one-hot ground-truth label.

\textbf{Consensus Divergence Consistency Regularization (CDCR)} We propose a joint objective that combines consensus-consistency and divergence-consistency losses between the predictions of the two auxiliary heads. For each image $i$ in a batch of $B$, the two auxiliary heads output logits (class, $c = 2$), which softmax turns into distributions:
\begin{equation}
\mathbf{p}_i = \mathrm{softmax}(\mathbf{\hat{y}}_{ResNet_{i}}),
\qquad
\mathbf{q}_i = \mathrm{softmax}(\mathbf{\hat{y}}_{DINO_{i}}).
\end{equation}
Each image is labeled \emph{agree} or \emph{disagree} by comparing the two hard
predictions:
\begin{equation}
a_i = \!\left[\arg\max_c p_{i,c} = \arg\max_c q_{i,c}\right].
\end{equation}
where each batch splits into an agreeing set
$\mathcal{A}=\{i : a_i = 1\}$ and a disagreeing set
$\mathcal{D}=\{i : a_i = 0\}$, and the two terms act on the two sets separately.
If images on two auxiliary heads already agree on the prediction, the consensus consistency loss pushes the averaged
prediction to be confident by minimizing its entropy:
\begin{align}
\mathcal{L}_{\text{cons}} &= - \frac{1}{|\mathcal{A}|}
\sum_{i \in \mathcal{A}} \sum_{c=1}^{C} \bar{m}_{i,c}\,\log \bar{m}_{i,c}.
\end{align}
where $\bar{\mathbf{m}}_i = \tfrac{1}{2}(\mathbf{p}_i + \mathbf{q}_i)$, the mean of predictions in the agreeing set.

In contrast, on the subset $\mathcal{D}$ of slices where the two auxiliary
predictions disagree, we impose a divergence loss that directly minimizes the
squared distance between the GSCE and LNCE logit vectors, encouraging the
two streams to reconcile their outputs rather than drift apart:
\begin{equation}
\mathcal{L}_{\text{div}} = \frac{1}{|\mathcal{D}|}
\sum_{i \in \mathcal{D}}
\big\| \mathbf{\hat{y}}_{\text{DINO}_i} - \mathbf{\hat{y}}_{\text{ResNet}_{i}} \big\|_2^2 .
\end{equation}
Together with the consensus consistency, it acts as a mutual-regularization signal, reducing cross-stream
disagreement without asserting any particular class, so that representational
consistency is enforced while the label supervision is left entirely to the
cross-entropy objective.
\subsection{Training and Optimization}

\subsubsection{Overall Objective}

The total training objective combines cross-entropy on the fused head,
auxiliary cross-entropy on both stream heads, and the CDCR term:

\begin{equation}
\mathcal{L}
= \mathcal{L}_\mathrm{CE}^\mathrm{Fused}
+ \lambda_\mathrm{aux}
  \left(\mathcal{L}_\mathrm{CE}^\mathrm{DINO}
      + \mathcal{L}_\mathrm{CE}^\mathrm{ResNet}\right)
+ \lambda_\mathrm{cons}\,\mathcal{L}_\mathrm{cons}
+ \lambda_\mathrm{div}\,\mathcal{L}_\mathrm{div}
\end{equation}

where $\lambda_\mathrm{aux}{=}0.3$,
$\lambda_\mathrm{cons}{=}0.1$, and
$\lambda_\mathrm{div}{=}0.1$.
Cross-entropy is computed with label smoothing $\varepsilon{=}0.05$.
Class-balanced weighting is applied to training cross-entropy only;
validation and test losses are unweighted.

\subsubsection{Optimizer and Learning Rate Schedule}

Parameters were divided into three groups with separate learning rates:
LoRA weights ($\eta_\mathrm{LoRA}{=}1{\times}10^{-4}$),
ResNet-18 layer4 backbone weights
($\eta_\mathrm{CNN}{=}1{\times}10^{-5}$), and all remaining trainable
parameters — projections, cross-attention blocks, and classification
heads — ($\eta_\mathrm{head}{=}2{\times}10^{-5}$). All groups utilized
AdamW with weight decay $\lambda{=}0.2$.

The learning rate schedule consisted of a linear warm-up over the first
3 epochs, followed by cosine annealing to zero over the remaining
epochs. Gradient norms were clipped to a maximum of 1.0 before each
parameter update.

\subsubsection{Patient-Balanced Sampling}

Each HR-pQCT volume yields correlated 168 2D slices per subject.
Naively shuffling the full slice set causes the model to receive
$\sim$168 correlated views of every patient per epoch, leading to
rapid training-set memorization. To mitigate this, a patient-balanced
sampler drew $N{=}16$ random slices per subject per epoch
(without replacement), reducing the effective epoch size from
$\sim$168$\times$$n_\mathrm{subj}$ to $16{\times}n_\mathrm{subj}$
gradient steps while cycling through a different random slice subset
each epoch.

\subsubsection{Training Protocol}

Models were trained for 30 epochs with a training batch size of 16.
Validation and test inference used a batch size of 32. Mixed-precision
training (AMP) with a GradScaler was used throughout. Best-checkpoint
selection was based on patient-level AUC on the validation set. A
separate model was trained for each of the four HR-pQCT acquisition
sites. All experiments were performed on a single NVIDIA RTX A5500 GPU with 24 GB of memory.

\subsubsection{Patient-Level Inference}

At inference, the 168 slices of each subject were processed independently by the model. In each image $i$, the fused-head probabilities $p^\mathrm{Fused}$ were reweighted according to the confidence agreement between the two auxiliary heads, such that

\begin{equation}
w_i = \mathbf{1}[\arg\max_c p_{i, c} = \arg\max_c q_{i,c}]
      \cdot \max_c\, p^\mathrm{Fused}_{i,c}.
\end{equation}

However, if all slices disagree (all weights zero), the unweighted mean is used as a fallback. The final patient-level predicted probability is written as

\begin{equation}
\hat{p}_\mathrm{patient}
= \begin{cases}
  \dfrac{\sum_i w_i\, p^\mathrm{fused}_{i}}{\sum_i w_i}
  & \text{if } \sum_i w_i > 0 \\[6pt]
  \dfrac{1}{N}\sum_i p^\mathrm{fused}_{i}
  & \text{otherwise}
  \end{cases}
\end{equation}

A subject is classified as osteoporotic if
$\hat{p}_\mathrm{patient} \geq t$, where $t{=}0.5$ is the default
decision threshold.

\section{Results}

\begin{table*}[t]
\caption{Slice-level comparison results across all four sites on the test set. Best value in each column is \textbf{bolded}.}
\begin{center}
\setlength{\tabcolsep}{3pt}
\renewcommand{\arraystretch}{1.2}
\resizebox{\textwidth}{!}{%
\begin{tabular}{|l|cccc|cccc|cccc|cccc|}
\hline
\multirow{2}{*}{\textbf{Model}} & \multicolumn{4}{c|}{\textbf{Distal Tibia}} & \multicolumn{4}{c|}{\textbf{Diaphyseal Tibia}} & \multicolumn{4}{c|}{\textbf{Distal Radius}} & \multicolumn{4}{c|}{\textbf{Diaphyseal Radius}} \\
\cline{2-17}
 & \textbf{Acc} & \textbf{F1} & \textbf{AUROC} & \textbf{AUPRC} & \textbf{Acc} & \textbf{F1} & \textbf{AUROC} & \textbf{AUPRC} & \textbf{Acc} & \textbf{F1} & \textbf{AUROC} & \textbf{AUPRC} & \textbf{Acc} & \textbf{F1} & \textbf{AUROC} & \textbf{AUPRC} \\
\hline
DenseNet-121 & 0.500 & 0.667 & 0.700 & 0.682 & 0.507 & 0.664 & 0.644 & 0.662 & 0.484 & 0.646 & 0.514 & 0.534 & 0.611 & 0.534 & 0.658 & 0.663 \\
ResNet-18 & 0.694 & 0.759 & 0.852 & 0.847 & 0.434 & 0.002 & 0.482 & 0.449 & 0.691 & \textbf{0.716} & 0.770 & 0.764 & 0.769 & 0.785 & 0.864 & 0.858 \\
ViT-S/16 & 0.745 & 0.763 & 0.839 & 0.859 & 0.531 & 0.607 & 0.558 & 0.525 & 0.662 & 0.672 & 0.725 & 0.726 & 0.690 & 0.655 & 0.771 & 0.810 \\
DINOv1 & 0.709 & 0.722 & 0.810 & 0.832 & \textbf{0.717} & \textbf{0.738} & \textbf{0.793} & 0.784 & 0.615 & 0.607 & 0.702 & 0.699 & 0.760 & 0.776 & 0.855 & 0.809 \\
DINOv2 & 0.764 & 0.775 & 0.852 & 0.872 & 0.694 & 0.710 & 0.781 & 0.794 & \textbf{0.720} & 0.712 & 0.798 & 0.781 & \textbf{0.818} & \textbf{0.820} & 0.873 & 0.769 \\
SynerFuseCT & \textbf{0.799} & \textbf{0.831} & \textbf{0.930} & \textbf{0.929} & 0.670 & 0.727 & 0.789 & \textbf{0.799} & 0.697 & 0.663 & \textbf{0.821} & \textbf{0.816} & 0.806 & 0.797 & \textbf{0.890} & \textbf{0.912} \\
\hline
\end{tabular}%
}
\label{tab:comparison_slice}
\end{center}
\end{table*}

\begin{table*}[htbp]
\caption{Patient-level comparison results across all four sites on the test set. Best value in each column is \textbf{bolded}.}
\begin{center}
\setlength{\tabcolsep}{3pt}
\renewcommand{\arraystretch}{1.2}
\resizebox{\textwidth}{!}{%
\begin{tabular}{|l|cccc|cccc|cccc|cccc|}
\hline
\multirow{2}{*}{\textbf{Model}} & \multicolumn{4}{c|}{\textbf{Distal Tibia}} & \multicolumn{4}{c|}{\textbf{Diaphyseal Tibia}} & \multicolumn{4}{c|}{\textbf{Distal Radius}} & \multicolumn{4}{c|}{\textbf{Diaphyseal Radius}} \\
\cline{2-17}
 & \textbf{Acc} & \textbf{F1} & \textbf{AUROC} & \textbf{AUPRC} & \textbf{Acc} & \textbf{F1} & \textbf{AUROC} & \textbf{AUPRC} & \textbf{Acc} & \textbf{F1} & \textbf{AUROC} & \textbf{AUPRC} & \textbf{Acc} & \textbf{F1} & \textbf{AUROC} & \textbf{AUPRC} \\
\hline
DenseNet-121 & 0.500 & 0.667 & 0.840 & 0.843 & 0.500 & 0.667 & 0.684 & 0.730 & 0.500 & 0.667 & 0.560 & 0.598 & 0.667 & 0.583 & 0.733 & 0.773 \\
ResNet-18 & 0.700 & 0.769 & 0.911 & 0.894 & 0.433 & 0.000 & 0.484 & 0.477 & \textbf{0.833} & \textbf{0.848} & 0.840 & 0.820 & \textbf{0.833} & \textbf{0.848} & \textbf{0.916} & 0.917 \\
ViT-S/16 & 0.700 & 0.727 & 0.840 & 0.869 & 0.533 & 0.611 & 0.587 & 0.576 & 0.733 & 0.750 & 0.791 & 0.788 & 0.700 & 0.667 & 0.796 & 0.847 \\
DINOv1 & 0.733 & 0.750 & 0.809 & 0.833 & \textbf{0.733} & \textbf{0.750} & \textbf{0.822} & \textbf{0.830} & 0.600 & 0.571 & 0.742 & 0.721 & 0.767 & 0.788 & 0.862 & 0.835 \\
DINOv2 & 0.800 & 0.813 & 0.889 & 0.903 & 0.700 & 0.710 & 0.791 & 0.812 & \textbf{0.833} & 0.828 & 0.844 & 0.823 & \textbf{0.833} & 0.828 & 0.893 & 0.803 \\
SynerFuseCT & \textbf{0.833} & \textbf{0.857} & \textbf{0.920} & \textbf{0.918} & 0.633 & 0.703 & 0.809 & 0.824 & 0.633 & 0.560 & \textbf{0.862} & \textbf{0.842} & \textbf{0.833} & 0.828 & 0.907 & \textbf{0.931} \\
\hline
\end{tabular}%
}
\label{tab:comparison_patient}
\end{center}
\end{table*}

This section is organized as follows. We first compare our approach against conventional state-of-the-art CNN baselines, e.g., ResNet-18~\cite{he2016deep}, DenseNet-121~\cite{8099726}, a transformer-based model (ViT)~\cite{dosovitskiy2021an}, and two self-supervised foundation models (DINO~\cite{caron2021emerging} and DINOv2~\cite{Oquab2024dinov2}), reporting results at both the slice level and the patient level on four different sites. Performance is quantified using accuracy (Acc), F1 score (F1), the area under the receiver operating characteristic (AUROC) curve, and the area under the precision–recall curve (AUPRC). Accuracy and F1 are computed at a fixed threshold of 0.5, whereas AUROC and AUPRC are threshold-free and therefore provide a more reliable measure of predictive performance. We then present an ablation study: starting from ResNet-18 and DINOv2 as standalone backbones, we progressively add LoRA, the bidirectional cross-attention module (BCAM), and the consensus–divergence (CDCR) loss, and finally assess the effect of removing the patient-balanced sampler. Additionally, we present a qualitative analysis of the model predictions.

\subsection{Comparison with Other Methods}

As reported in Table~\ref{tab:comparison_slice}, SynerFuseCT achieves the highest AUPRC across all four sites. The most consistent gains are observed at the Distal Tibia, where SynerFuseCT attains an AUROC of 0.930 and an AUPRC of 0.929; the Distal Radius and Diaphyseal Radius likewise show improved AUROC and AUPRC relative to competing methods. At the Diaphyseal Tibia, DINOv1 yields higher Accuracy, F1, and AUROC, suggesting that fusion is detrimental at this site. We attribute this to the weak standalone performance of ResNet-18, which reaches an AUROC of only 0.482 at the Diaphyseal Tibia, ultimately undermining the synergistic fusion. We further note that several baselines report higher Accuracy and F1 at three of the sites; both metrics are threshold-dependent (computed at 0.5), whereas the threshold-free AUROC and AUPRC are more reliable indicators of predictive performance. AUROC measures how effectively the model ranks positive samples (osteoporosis) above negative samples (control), whereas AUPRC emphasizes the quality of positive-class retrieval by rewarding true-positive detections and penalizing false positives, e.g., negative samples (control) incorrectly classified as positive (osteoporosis). Under these two metrics, SynerFuseCT surpasses both of its individual constituents, DINOv2 and ResNet-18, in slice-level classification across all anatomical sites. Even at the Diaphyseal Tibia, where SynerFuseCT is weakest overall, it still outperforms individual networks, with AUROC 0.789 (vs.\ 0.781 for DINOv2 and 0.482 for ResNet-18) and AUPRC 0.799 (vs.\ 0.794 and 0.449, respectively). Overall, synergistic fusion improves over the individual backbones on the threshold-free metrics, indicating its value for osteoporosis classification in HR-pQCT.

At the patient level (Table~\ref{tab:comparison_patient}), a similar trend emerges: for the Distal Tibia, SynerFuseCT outperforms all competing methods across the four metrics. One notable difference is that ResNet-18 provides a stronger baseline at the patient level, particularly for the Distal Radius and Diaphyseal Radius, where it attains AUROCs of 0.840 and 0.916, respectively. At the Diaphyseal Radius, fusion slightly lowers the AUROC to 0.907—in contrast to the Distal Tibia, where synergistic fusion improves it: there, despite ResNet-18 (0.911) exceeding DINOv2 (0.889), fusion still yields a further gain over both branches. The broader pattern is that fusion improves the AUROC whenever DINOv2 is at least as strong as the CNN branch. Because this fusion scheme is agnostic to the choice of backbones and can be applied to any pairing of conventional and foundation models, further study is warranted to identify which model combination best supports classification at diaphyseal sites.

\subsection{Ablation Study}

\begin{table*}[t]
\caption{Test-set performance of ablation configurations at the Distal Tibia site. The second column shows three strategies for fine-tuning the DINOv2 stream: linear probing (LP), partial fine-tuning, and LoRA. The best value in each column is \textbf{bolded}.}
\begin{center}
\setlength{\tabcolsep}{3pt}
\renewcommand{\arraystretch}{1.2}
\resizebox{\textwidth}{!}{%
\begin{tabular}{|l|c|c|c|c|cccccc|cccccc|}
\hline
\multirow{2}{*}{\textbf{Model}} & \textbf{DINOv2} & \multirow{2}{*}{\textbf{BCAM}} & \multirow{2}{*}{\textbf{CDCR}} & \multirow{2}{*}{\textbf{Sampler}} & \multicolumn{6}{c|}{\textbf{Slice-level}} & \multicolumn{6}{c|}{\textbf{Patient-level}} \\
\cline{6-17}
 & \textbf{FT Strategy} & & & & \textbf{Acc} & \textbf{Sens} & \textbf{Spec} & \textbf{F1} & \textbf{AUROC} & \textbf{AUPRC} & \textbf{Acc} & \textbf{Sens} & \textbf{Spec} & \textbf{F1} & \textbf{AUROC} & \textbf{AUPRC} \\
\hline
ResNet-18 & --- & --- & --- & \cmark & 0.694 & 0.962 & 0.427 & 0.759 & 0.852 & 0.847 & 0.700 & \textbf{1.000} & 0.400 & 0.769 & 0.911 & 0.894 \\
DINOv2 & LP & --- & --- & \cmark & 0.584 & 0.558 & 0.609 & 0.573 & 0.609 & 0.562 & 0.600 & 0.533 & 0.667 & 0.571 & 0.667 & 0.639 \\
DINOv2 & Partial FT & --- & --- & \cmark & 0.674 & 0.403 & \textbf{0.945} & 0.553 & 0.783 & 0.807 & 0.733 & 0.467 & \textbf{1.000} & 0.636 & 0.831 & 0.850 \\
DINOv2 & LoRA & --- & --- & \cmark & 0.764 & 0.814 & 0.714 & 0.775 & 0.852 & 0.872 & 0.800 & 0.867 & 0.733 & 0.813 & 0.889 & 0.903 \\
Both & LoRA & \xmark & \xmark & \cmark & 0.692 & \textbf{0.994} & 0.391 & 0.764 & 0.848 & 0.817 & 0.700 & \textbf{1.000} & 0.400 & 0.769 & 0.871 & 0.845 \\
Both & LoRA & \cmark & \xmark & \cmark & 0.758 & 0.964 & 0.551 & 0.799 & 0.863 & 0.846 & 0.800 & \textbf{1.000} & 0.600 & 0.833 & 0.884 & 0.864 \\
Both & LoRA & \cmark & \cmark & \xmark & 0.742 & 0.966 & 0.518 & 0.789 & 0.873 & 0.851 & 0.767 & \textbf{1.000} & 0.533 & 0.811 & 0.893 & 0.874 \\
Both & LoRA & \cmark & \cmark & \cmark & \textbf{0.799} & 0.989 & 0.608 & \textbf{0.831} & \textbf{0.930} & \textbf{0.929} & \textbf{0.833} & \textbf{1.000} & 0.667 & \textbf{0.857} & \textbf{0.920} & \textbf{0.918} \\
\hline
\end{tabular}%
}
\label{tab:ablation_DisT}
\end{center}
\end{table*}

To isolate the contribution of each component, we conduct an ablation study in the Distal Tibia site, shown in Table~\ref{tab:ablation_DisT}. We perform both slice-level and patient-level performance analysis. The patient-balanced sampler is kept active throughout, except before the final configuration, where it is removed—ensuring that the sampler performance is also measured individually. At the slice level, LoRA fine-tuning of DINOv2 yields the largest single improvement, reaching an AUROC of 0.852 and an AUPRC of 0.872, while ResNet-18 attains lower but competitive scores (AUROC 0.852, AUPRC 0.847). Adding the bidirectional cross-attention module (BCAM) raises the AUROC to 0.863, with a marginal decrease in AUPRC relative to ResNet-18 (0.846 vs.\ 0.847). Incorporating the CDCR provides a further gain, pushing both metrics to 0.930 (AUROC) and 0.929 (AUPRC). The patient-balanced sampler also contributes positively: removing it lowers the slice-level AUPRC. A consistent pattern is observed at the patient level, and the full combination of BCAM, CDCR, and the patient-balanced sampler achieves the highest AUROC (0.920) and AUPRC (0.918) on the Distal Tibia dataset.

\subsection{Qualitative Visualization of Model Activations}

\begin{figure*}[htbp]
    \centering
    \includegraphics[width=\textwidth]{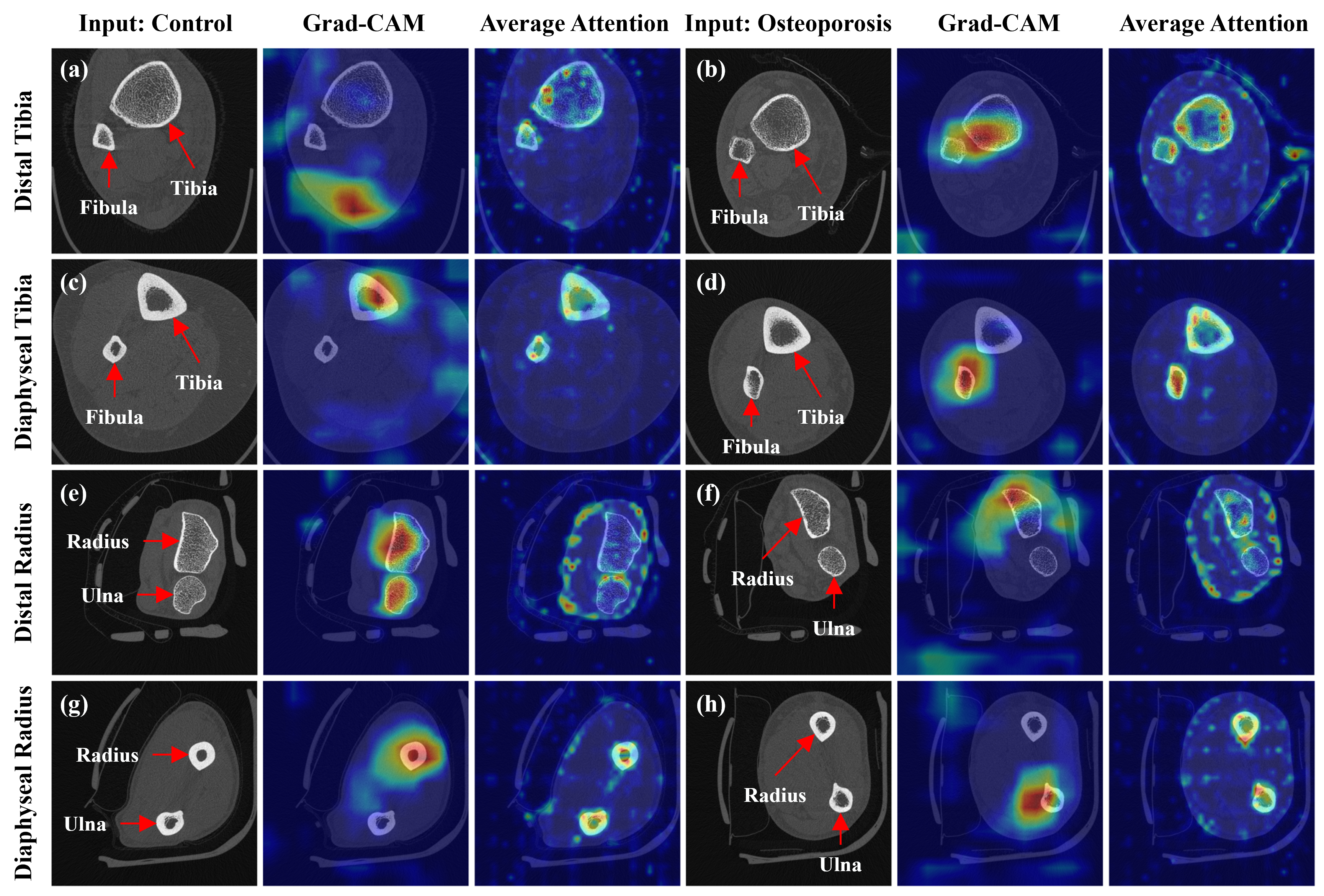}
    \caption{Visualization of LNCE Grad-CAM and GSCE average CLS-to-patch attention maps for representative control and osteoporotic images across four HR-pQCT acquisition sites. For each group, columns show the input image, Grad-CAM activation, and averaged last-block attention map, respectively. Warmer colors denote higher relevance, and maps are overlaid on the input.}
    \label{fig:visualize_correct}
\end{figure*}

To qualitatively assess the complementary representations learned by each stream of SynerFuseCT, we overlay Grad-CAM activation maps from the ResNet-18 stream (LNCE) and CLS-to-patch self-attention maps from the DINOv2 stream (GSCE) on sample HR-pQCT images from each anatomical site in Fig.~\ref{fig:visualize_correct}. All displayed samples were correctly classified by the model. For the LNCE stream, Grad-CAM computes the gradient of the fused head logit with respect to the final convolutional feature maps, thereby highlighting spatial regions whose activation most influenced the predicted class score~\cite{Selvaraju2017}. For the GSCE stream, we extract the post-softmax CLS-to-patch attention weights from the final transformer block and average across all six attention heads. 

In Fig.~\ref{fig:visualize_correct} (a), gradients from LNCE are concentrated on the soft tissue portions in the lower region of the HR-pQCT image, while the GSCE attention is distributed broadly across the cortical and trabecular structures of the tibia and fibula. Panels (b)–(d) show similar global coverage from the GSCE stream, while the LNCE Grad-CAM exhibits locally specific patterns: gradient activation spanning both bones in (b), localized to the tibia in (c), and to the fibula in (d). In the Distal Radius samples exhibited in Fig.~\ref{fig:visualize_correct} (e), the CNN activations cover a broad region containing both the radius and ulna and concentrate near the top of the radius in (f). The GSCE attention maps, by contrast, highlight both bones as well as the border of the soft tissue region. Although the precise information being extracted by the foundation model from the soft tissue periphery remains an open question, prior work has reported that soft tissues, not just bones, may contain predictive signal for osteoporosis status in HR-pQCT images~\cite{Subah2026}. In panels (g) and (h), the LNCE stream localizes gradients to either the radius or ulna, respectively, in the Diaphyseal Radius site, while the GSCE stream maintains a broader bilateral focus across both bones. Although this analysis does not constitute a formal interpretability evaluation ~\cite{Chung2025} and further quantitative assessment is warranted, it provides qualitative evidence that the two streams encode complementary spatial information, supporting the rationale for their synergistic fusion in SynerFuseCT.

\section{Discussion}

The proposed SynerFuseCT framework synergistically integrates conventional and foundation model streams to utilize the complementary information encoded within the high spatial resolution of HR-pQCT images. SynerFuseCT demonstrates competitive performance against single-stream CNN, ViT, and foundation-model baselines across most anatomical sites, as measured by AUROC and AUPRC for binary osteoporosis classification. At the distal tibia, the model achieves particularly strong slice-level and patient-level AUROC values of 0.930 and 0.920, respectively. This can be attributed to the rich trabecular microarchitecture present at distal sites, which undergoes measurable deterioration with osteoporosis and provides an additional discriminative signal to cortical bone changes \cite{Agarwal2024}. In contrast, diaphyseal sites are characterized by thick cortical shells and negligible trabecular content, which may account for the comparatively reduced performance of the ResNet-18 model at the Diaphyseal Tibia. 

The main findings of this study are as follows. First, among the fine-tuning strategies evaluated, LoRA adaptation of the frozen DINOv2 backbone yields the strongest performance on the Distal Tibia dataset, outperforming both linear probing and partial fine-tuning, consistent with prior literature~\cite{10_Kim2025}. Second, SynerFuseCT generally outperforms standalone ResNet-18 and DINOv2 baselines across sites at both the image and patient levels in terms of AUROC and AUPRC, effectively utilizing the complementary inductive biases of the two architectures. Third, the proposed bidirectional cross-attention module outperforms naive feature concatenation (row 6 vs 5 in Table~\ref{tab:ablation_DisT}) at the Distal Tibia site, and the subsequent addition of CDCR further improves performance by encouraging prediction agreement between the two auxiliary heads. Collectively, this demonstrates a viable pathway for adapting a natural-domain pretrained foundation model to a specialized medical imaging modality such as HR-pQCT. Fourth, the patient-balanced sampler improves model performance in both threshold-dependent and threshold-independent metrics in Distal Tibia by increasing intra-epoch training diversity through the random selection of 16 slices per subject rather than exposing the model to all 168 correlated slices of a 3D scan per epoch.

\begin{figure}[htbp]
    \centering
    \includegraphics[width=\columnwidth]{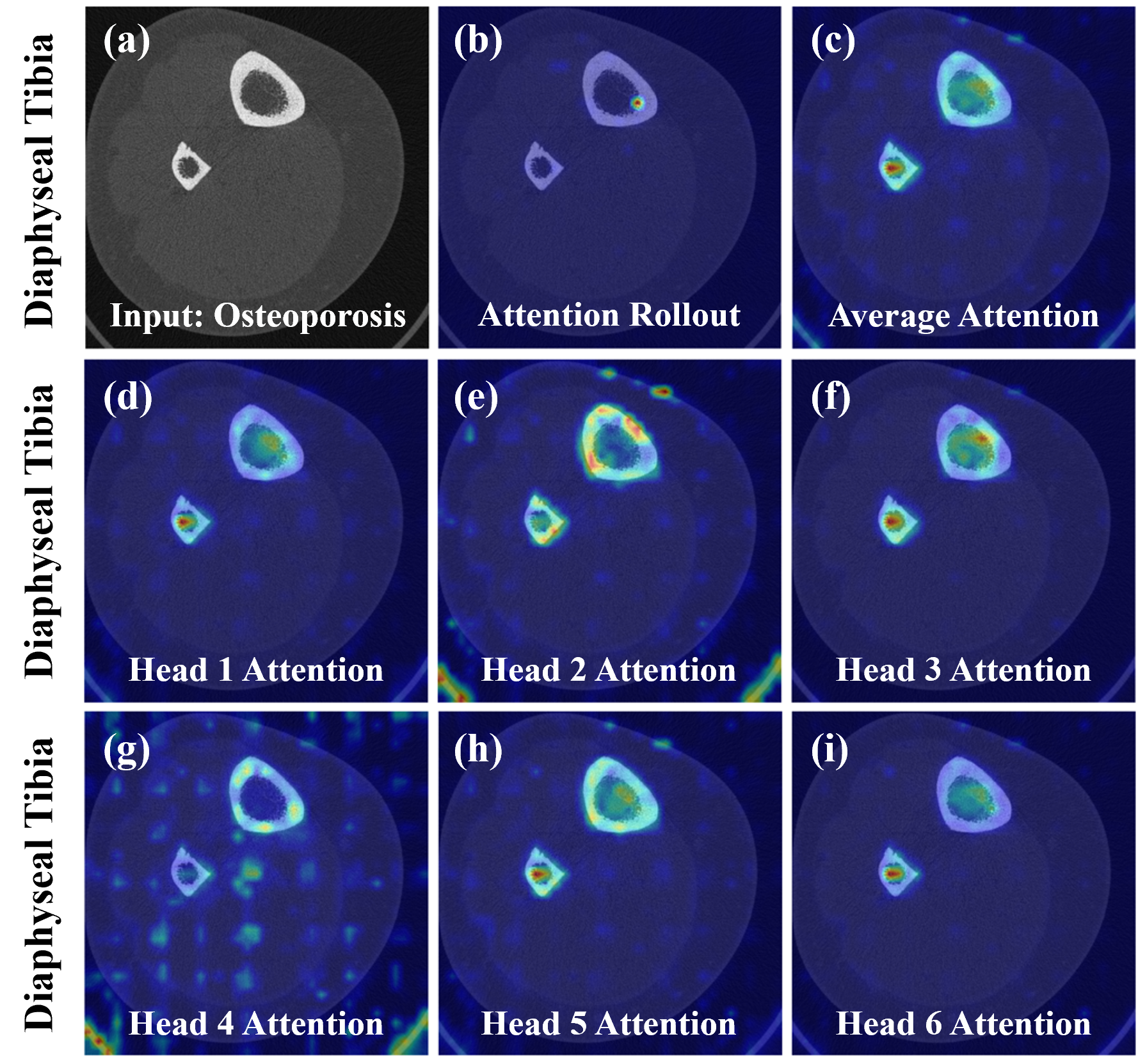}
    \caption{Per-head CLS-to-patch attention maps from the GSCE branch final DINOv2 encoder block for a representative Diaphyseal Tibia osteoporosis case, alongside full-depth attention rollout and the average across all six heads.}
    \label{fig:visualize_head}
\end{figure}

Qualitative visualization of LNCE Grad-CAM and GSCE attention heatmaps provides insight into the complementary representations learned by each stream. As observed in Fig.~\ref{fig:visualize_correct}, the local receptive fields of the convolutional stream produce spatially specific, region-level gradient responses, whereas the global self-attention mechanism of the fine-tuned foundation model yields distributed representations that span larger anatomical extents. Fig.~\ref{fig:visualize_head} (a) presents a correctly classified osteoporotic image from the Diaphyseal Tibia site. Panel (b) shows the full-depth attention rollout~\cite{abnar-zuidema-2020}, which indicates the CLS token attending predominantly to the tibia. Panels (d)–(i) display the six individual head attention maps from the final DINOv2 ViT-S/14 encoder block (GSCE), with (c) showing their average. We report both full-depth rollout and last-block attention following the established convention for DINO-pretrained models, whose final-block heads are known to produce semantically coherent, object-segmenting maps as an emergent property of the self-supervised training objective \cite{caron2021emerging}. Notably, heads (d), (h), and (i) attend primarily to the fibula trabecular bone with partial focus on the tibia trabecular bone; head (f) covers trabecular structures in both the tibia and fibula; head (e) attends to cortical regions of both the tibia and fibula; and head (g) exhibits a more globally distributed response. This suggests that the individual attention heads specialize in distinct anatomical features and collectively capture the global semantic context.

\begin{figure}[t]
    \centering
    \includegraphics[width=\columnwidth]{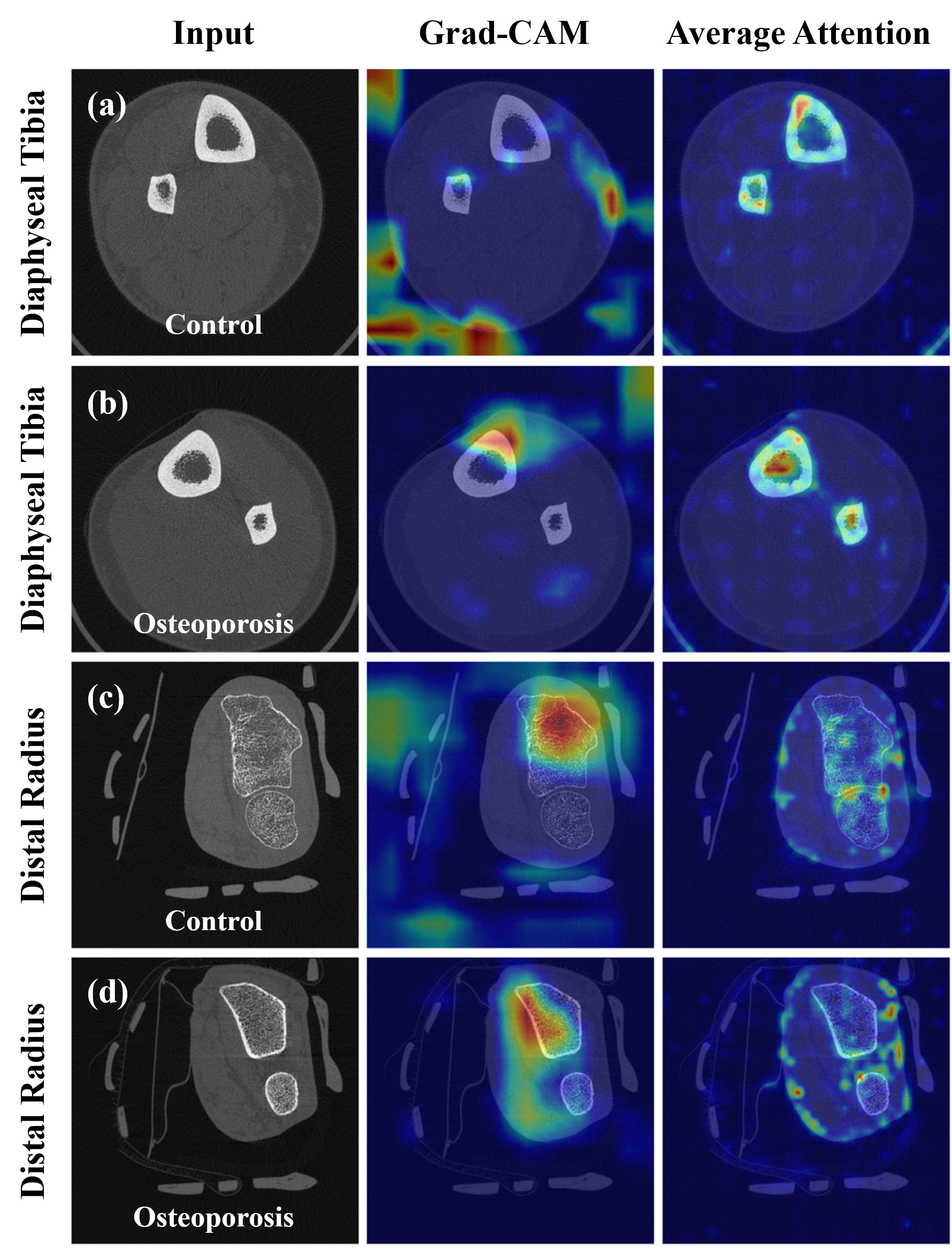}
    \caption{Grad-CAM and averaged last-block attention maps for misclassified examples from the Diaphyseal Tibia and Distal Radius sites, showing one control and one osteoporotic subject per site.}
    \label{fig:visualize_wrong}
\end{figure}

Fig.~\ref{fig:visualize_wrong} presents misclassified examples from the diaphyseal tibia and distal radius sites; the sites with comparatively weaker point-metric performance at the default decision threshold. Panels (a) and (b) depict control and osteoporotic diaphyseal tibia subjects, respectively. The LNCE Grad-CAM activates entirely outside the anatomical region of interest in (a), and localizes to the thick cortical shell in (b). These activation patterns likely contribute to the erroneous fused predictions and are consistent with the standalone ResNet-18's poor performance at this site. In panels (c) and (d), the distal radius samples carry ground truth labels of control and osteoporosis, respectively, yet the input images exhibit atypical morphology. Panel (c) displays notably thin cortical bone with partially deteriorated trabeculae, while (d) presents thicker cortical bone with complex trabecular networks. Although both streams produce anatomically plausible activation patterns, the ambiguous image characteristics themselves likely underlie the model's mispredictions in these cases.

The proposed study has few limitations. First, although the dataset comprises an extensive 103,656 2D images, these were acquired from 160 subjects in total. Since images from the same subject are correlated, the dataset has limited diversity. Furthermore, as data were collected from a single institution, the generalizability of the proposed model to external cohorts remains untested. The model was trained on 2D slices due to computational constraints and dataset size considerations, which restrict the volumetric contextual information available in 3D scans. Nonetheless, SynerFuseCT represents the first deep-learning-based framework toward fully automated osteoporosis classification from HR-pQCT images and demonstrates an effective strategy for adapting pretrained foundation models to specialized medical imaging modalities. Future work will focus on expanding the framework to multi-site datasets to improve generalizability, incorporating true volumetric inputs, exploring alternative foundation model and conventional backbone combinations, and extending the binary classification scheme to a three-class formulation distinguishing osteoporosis, osteopenia, and healthy controls.

\section{Conclusion}

We present SynerFuseCT, a dual-stream fusion framework for fully automated osteoporosis classification from HR-pQCT images. The framework integrates a global semantic context extractor (GSCE) built upon a pretrained DINOv2 vision foundation model with a local neighborhood context extractor (LNCE) implemented using a ResNet-18 convolutional network. Across four anatomical sites, SynerFuseCT achieves a mean patient-level AUROC of 0.875 and AUPRC of 0.879, consistently outperforming individual streams. Qualitative analysis of model activation reveals that the GSCE branch consistently attends to both bones, and occasionally extends to the surrounding soft tissues. In contrast, the LNCE branch tends to produce spatially specific gradient activations localized to a particular region. These complementary activation patterns demonstrate the potential of targeted fusion strategies to effectively integrate vision foundation models with conventional architectures for specialized high-resolution medical imaging modalities. This work is currently focused on binary osteoporosis classification using 2D HR-pQCT slices acquired from a single center; future work will extend the framework to larger multi-center datasets and volumetric inputs for improved generalizability and diagnostic scope.

\bibliographystyle{IEEEtran}

\bibliography{cas-ref}

\begin{thebibliography}{10}
\providecommand{\url}[1]{#1}
\csname url@samestyle\endcsname
\providecommand{\newblock}{\relax}
\providecommand{\bibinfo}[2]{#2}
\providecommand{\BIBentrySTDinterwordspacing}{\spaceskip=0pt\relax}
\providecommand{\BIBentryALTinterwordstretchfactor}{4}
\providecommand{\BIBentryALTinterwordspacing}{\spaceskip=\fontdimen2\font plus
\BIBentryALTinterwordstretchfactor\fontdimen3\font minus \fontdimen4\font\relax}
\providecommand{\BIBforeignlanguage}[2]{{%
\expandafter\ifx\csname l@#1\endcsname\relax
\typeout{** WARNING: IEEEtran.bst: No hyphenation pattern has been}%
\typeout{** loaded for the language `#1'. Using the pattern for}%
\typeout{** the default language instead.}%
\else
\language=\csname l@#1\endcsname
\fi
#2}}
\providecommand{\BIBdecl}{\relax}
\BIBdecl

\bibitem{LeBoff2022}
M.~S. LeBoff \emph{et~al.}, ``The clinician’s guide to prevention and treatment of osteoporosis,'' \emph{Osteoporosis International}, vol.~33, no.~10, pp. 2049--2102, Apr. 2022.

\bibitem{Kanis2008}
J.~A. Kanis, E.~V. McCloskey, H.~Johansson, A.~Oden, L.~J. Melton, and N.~Khaltaev, ``A reference standard for the description of osteoporosis,'' \emph{Bone}, vol.~42, no.~3, pp. 467--475, Mar. 2008.

\bibitem{Johnell2006}
O.~Johnell and J.~A. Kanis, ``An estimate of the worldwide prevalence and disability associated with osteoporotic fractures,'' \emph{Osteoporosis International}, vol.~17, no.~12, pp. 1726--1733, Sep. 2006.

\bibitem{Choksi2018}
P.~Choksi, K.~J. Jepsen, and G.~A. Clines, ``The challenges of diagnosing osteoporosis and the limitations of currently available tools,'' \emph{Clinical Diabetes and Endocrinology}, vol.~4, no.~1, p.~12, May 2018.

\bibitem{Fuller2015}
H.~Fuller, R.~Fuller, and R.~M.~R. Pereira, ``High resolution peripheral quantitative computed tomography for the assessment of morphological and mechanical bone parameters,'' \emph{Revista Brasileira de Reumatologia (English Edition)}, vol.~55, no.~4, pp. 352--362, Jul. 2015.

\bibitem{Warden2025}
S.~J. Warden \emph{et~al.}, ``Reference data and predictors of {HR‐pQCT}‐derived muscle density and its prediction of physical performance,'' \emph{Journal of Cachexia, Sarcopenia and Muscle}, vol.~16, no.~4, p. e70029, Jul. 2025.

\bibitem{Okazaki2016}
N.~Okazaki, A.~J. Burghardt, K.~Chiba, A.~L. Schafer, and S.~Majumdar, ``Bone microstructure in men assessed by {HR-pQCT}: Associations with risk factors and differences between men with normal, low, and osteoporosis-range areal {BMD},'' \emph{Bone Reports}, vol.~5, pp. 312--319, Dec. 2016.

\bibitem{Cheng2024}
K.~Y.-K. Cheng \emph{et~al.}, ``Identification of osteosarcopenia by high-resolution peripheral quantitative computed tomography,'' \emph{Journal of Personalized Medicine}, vol.~14, no.~9, p. 935, Sep. 2024.

\bibitem{Agarwal2024}
S.~Agarwal \emph{et~al.}, ``{HR-pQCT} reveals marked trabecular and cortical structural deficits in women with pregnancy and lactation-associated osteoporosis ({PLO}),'' \emph{Journal of Bone and Mineral Research}, vol.~40, no.~1, pp. 38--49, Jan. 2025.

\bibitem{Shen2026}
X.~Shen, J.~Xiong, S.~Wang, G.~Hu, H.~Liu, and S.~Zhang, ``Application of machine learning in osteoporosis screening: a narrative review,'' \emph{npj Digital Medicine}, vol.~9, no.~1, p. 589, Apr. 2026.

\bibitem{Bilecik2026}
N.~A. Bilecik, L.~Uğur, E.~\"{O}ten, and M.~{\c{C}}apraz, ``Machine learning-based automatic diagnosis of osteoporosis using bone mineral density measurements,'' \emph{Journal of Clinical Medicine}, vol.~15, no.~2, p. 549, Jan. 2026.

\bibitem{Lu2023}
S.~Lu \emph{et~al.}, ``Machine learning applied to {HR-pQCT} images improves fracture discrimination provided by {DXA} and clinical risk factors,'' \emph{Bone}, vol. 168, p. 116653, Mar. 2023.

\bibitem{Subah2026}
M.~R. Subah, M.~A.~G. Zilani, T.~L. Nickolas, M.~R. Allen, S.~J. Warden, and R.~K. Surowiec, ``Transformer-based multi-region segmentation and radiomic analysis of {HR-pQCT} imaging for osteoporosis classification,'' arXiv:2603.09137v2, 2026.

\bibitem{2_Yamamoto2020}
N.~Yamamoto \emph{et~al.}, ``Deep learning for osteoporosis classification using hip radiographs and patient clinical covariates,'' \emph{Biomolecules}, vol.~10, no.~11, p. 1534, Nov. 2020.

\bibitem{40_Sukegawa2022}
S.~Sukegawa \emph{et~al.}, ``Identification of osteoporosis using ensemble deep learning model with panoramic radiographs and clinical covariates,'' \emph{Scientific Reports}, vol.~12, no.~1, p. 6088, Apr. 2022.

\bibitem{1_Zhang2024}
K.~Zhang \emph{et~al.}, ``{DeepmdQCT}: A multitask network with domain invariant features and comprehensive attention mechanism for quantitative computer tomography diagnosis of osteoporosis,'' \emph{Computers in Biology and Medicine}, vol. 170, p. 107916, Mar. 2024.

\bibitem{8_Lee2026}
K.-X.~A. Lee \emph{et~al.}, ``Enhanced osteoporosis screening via multi-output deep learning: Segmentation and classification of metacarpal radiographs,'' \emph{European Journal of Radiology}, vol. 194, p. 112507, Jan. 2026.

\bibitem{42_Jang2020}
M.~Jang, M.~Kim, S.~J. Bae, S.~H. Lee, J.-M. Koh, and N.~Kim, ``Opportunistic osteoporosis screening using chest radiographs with deep learning: Development and external validation with a cohort dataset,'' \emph{Journal of Bone and Mineral Research}, vol.~37, no.~2, pp. 369--377, Feb. 2022.

\bibitem{Selvaraju2017}
R.~R. Selvaraju, M.~Cogswell, A.~Das, R.~Vedantam, D.~Parikh, and D.~Batra, ``{Grad-CAM}: Visual explanations from deep networks via gradient-based localization,'' in \emph{2017 IEEE International Conference on Computer Vision (ICCV)}, 2017, pp. 618--626.

\bibitem{Shamshad2023}
F.~Shamshad \emph{et~al.}, ``Transformers in medical imaging: A survey,'' \emph{Medical Image Analysis}, vol.~88, p. 102802, Aug. 2023.

\bibitem{dosovitskiy2021an}
\BIBentryALTinterwordspacing
A.~Dosovitskiy \emph{et~al.}, ``An image is worth 16x16 words: Transformers for image recognition at scale,'' in \emph{International Conference on Learning Representations}, 2021. [Online]. Available: \url{https://openreview.net/forum?id=YicbFdNTTy}
\BIBentrySTDinterwordspacing

\bibitem{caron2021emerging}
M.~Caron \emph{et~al.}, ``Emerging properties in self-supervised vision transformers,'' in \emph{2021 IEEE/CVF international conference on computer vision (ICCV)}, 2021, pp. 9630--9640.

\bibitem{Oquab2024dinov2}
\BIBentryALTinterwordspacing
M.~Oquab \emph{et~al.}, ``{DINO}v2: Learning robust visual features without supervision,'' \emph{Transactions on Machine Learning Research}, 2024. [Online]. Available: \url{https://openreview.net/forum?id=a68SUt6zFt}
\BIBentrySTDinterwordspacing

\bibitem{Huix2024}
J.~P. Huix, A.~R. Ganeshan, J.~F. Haslum, M.~Söderberg, C.~Matsoukas, and K.~Smith, ``Are natural domain foundation models useful for medical image classification?'' in \emph{2024 IEEE/CVF Winter Conference on Applications of Computer Vision (WACV)}, 2024, pp. 7619--7628.

\bibitem{abnar-zuidema-2020}
\BIBentryALTinterwordspacing
S.~Abnar and W.~Zuidema, ``Quantifying attention flow in transformers,'' in \emph{Proceedings of the 58th Annual Meeting of the Association for Computational Linguistics}, Jul. 2020, pp. 4190--4197. [Online]. Available: \url{https://aclanthology.org/2020.acl-main.385/}
\BIBentrySTDinterwordspacing

\bibitem{11094453}
Q.~Ma, J.~Zhang, Z.~Li, L.~Qi, Q.~Yu, and Y.~Shi, ``Steady progress beats stagnation: Mutual aid of foundation and conventional models in mixed domain semi-supervised medical image segmentation,'' in \emph{2025 IEEE/CVF Conference on Computer Vision and Pattern Recognition (CVPR)}, 2025, pp. 5175--5185.

\bibitem{Sarmadi2024}
A.~Sarmadi, Z.~S. Razavi, A.~J. van Wijnen, and M.~Soltani, ``Comparative analysis of vision transformers and convolutional neural networks in osteoporosis detection from {X}-ray images,'' \emph{Scientific Reports}, vol.~14, no.~1, p. 18007, Aug. 2024.

\bibitem{Huang2026}
W.~Huang \emph{et~al.}, ``Intelligent identification of osteoporosis on hip {X}-rays using vision transformer,'' \emph{Bone Reports}, vol.~28, p. 101898, Mar. 2026.

\bibitem{3_Wang2025}
W.~Wang \emph{et~al.}, ``Enhanced diagnosis of osteoporosis using vision transformer with lumbar {MRI},'' \emph{BMC Medical Imaging}, vol.~25, no.~1, p. 424, Oct. 2025.

\bibitem{Muhammad2025}
I.~Muhammad, R.~S. Rao, and B.~Lee, ``{BONE-Net}: A novel hybrid deep-learning model for effective osteoporosis detection,'' \emph{PLOS One}, vol.~20, no.~10, p. e0334664, Oct. 2025.

\bibitem{Baharoon2023}
M.~Baharoon, W.~Qureshi, J.~Ouyang, Y.~Xu, A.~Aljouie, and W.~Peng, ``Evaluating general purpose vision foundation models for medical image analysis: An experimental study of {DINO}v2 on radiology benchmarks,'' arXiv:2312.02366v4, 2024.

\bibitem{Mohan2025}
J.~Mohan, A.~Sivasubramanian, S.~V., and V.~Ravi, ``Enhancing skin disease classification leveraging transformer-based deep learning architectures and explainable {AI},'' \emph{Computers in Biology and Medicine}, vol. 190, p. 110007, May 2025.

\bibitem{10_Kim2025}
J.~Kim, S.~Kwak, H.~Lee, J.~Chang, and S.~M. Park, ``Explainable opportunistic osteoporosis screening from chest {X}-rays: a retrospective comparison of foundation models,'' \emph{Osteoporosis International}, vol.~37, no.~1, pp. 69--79, Jan. 2026.

\bibitem{Alain2016}
G.~Alain and Y.~Bengio, ``Understanding intermediate layers using linear classifier probes,'' arXiv:1610.01644, 2016.

\bibitem{hu2022lora}
\BIBentryALTinterwordspacing
E.~J. Hu \emph{et~al.}, ``Lo{RA}: Low-rank adaptation of large language models,'' in \emph{International Conference on Learning Representations}, 2022. [Online]. Available: \url{https://openreview.net/forum?id=nZeVKeeFYf9}
\BIBentrySTDinterwordspacing

\bibitem{Chen2022}
R.~J. Chen \emph{et~al.}, ``Scaling vision transformers to gigapixel images via hierarchical self-supervised learning,'' in \emph{2022 IEEE/CVF Conference on Computer Vision and Pattern Recognition (CVPR)}, 2022, pp. 16\,123--16\,134.

\bibitem{Nie2022}
Y.~Nie, P.~Sommella, M.~Carratù, M.~O’Nils, and J.~Lundgren, ``A deep {CNN} transformer hybrid model for skin lesion classification of dermoscopic images using focal loss,'' \emph{Diagnostics}, vol.~13, no.~1, p.~72, Dec. 2022.

\bibitem{Santeramo2026}
R.~Santeramo, I.~Zubarev, and F.~Jug, ``{MamaDino}: A hybrid vision model for breast cancer 3-year risk prediction,'' arXiv:2602.13930v2, 2026.

\bibitem{https://doi.org/10.48550/arxiv.2607.22068}
Y.~Wang and H.~Yang, ``Rethinking multi-branch and cross-backbone fusion for vehicle re-identification under foundation-model pretraining,'' arXiv:2607.22068v3, 2026.

\bibitem{https://doi.org/10.48550/arxiv.2507.19843}
M.~Tschuchnig, M.~Gadermayr, and K.~Djemal, ``Hybrid deep learning and handcrafted feature fusion for mammographic breast cancer classification,'' arXiv:2507.19843, 2025.

\bibitem{Matsoukas2022}
C.~Matsoukas, J.~F. Haslum, M.~Sorkhei, M.~Soderberg, and K.~Smith, ``What makes transfer learning work for medical images: Feature reuse \& other factors,'' in \emph{2022 IEEE/CVF Conference on Computer Vision and Pattern Recognition (CVPR)}, Jun. 2022, pp. 9215--9224.

\bibitem{Warden2021}
S.~J. Warden, Z.~Liu, R.~K. Fuchs, B.~van Rietbergen, and S.~M. Moe, ``Reference data and calculators for second-generation {HR-pQCT} measures of the radius and tibia at anatomically standardized regions in {White} adults,'' \emph{Osteoporosis International}, vol.~33, no.~4, pp. 791--806, Apr. 2022.

\bibitem{Sode2011}
M.~Sode, A.~J. Burghardt, J.-B. Pialat, T.~M. Link, and S.~Majumdar, ``Quantitative characterization of subject motion in {HR-pQCT} images of the distal radius and tibia,'' \emph{Bone}, vol.~48, no.~6, pp. 1291--1297, Jun. 2011.

\bibitem{Olga2015}
O.~Russakovsky \emph{et~al.}, ``{ImageNet Large Scale Visual Recognition Challenge},'' \emph{International Journal of Computer Vision (IJCV)}, vol. 115, no.~3, pp. 211--252, 2015.

\bibitem{10635887}
B.~P. Veasey and A.~A. Amini, ``Parameter-efficient fine-tuning of {DINO}v2 vision transformers for lung nodule classification,'' in \emph{2024 IEEE International Symposium on Biomedical Imaging (ISBI)}, 2024, pp. 1--5.

\bibitem{3524938.3525913}
R.~Xiong \emph{et~al.}, ``On layer normalization in the transformer architecture,'' in \emph{Proceedings of the 37th International Conference on Machine Learning}, 2020, pp. 10\,524--10\,533.

\bibitem{9157752}
Z.~Hu, G.~Feng, J.~Sun, L.~Zhang, and H.~Lu, ``Bi-directional relationship inferring network for referring image segmentation,'' in \emph{2020 IEEE/CVF Conference on Computer Vision and Pattern Recognition (CVPR)}, 2020, pp. 4423--4432.

\bibitem{10.1145/3777577.3777655}
W.~Li and X.~Chang, ``{BCAM}: Bidirectional cross-attention mechanism for cancer survival analysis,'' in \emph{Proceedings of the 2025 6th International Symposium on Artificial Intelligence for Medical Sciences}, 2026, pp. 475--480.

\bibitem{hiller2024perceiving}
M.~Hiller, K.~A. Ehinger, and T.~Drummond, ``Perceiving longer sequences with bi-directional cross-attention transformers,'' in \emph{Advances in Neural Information Processing Systems}, vol.~37, 2024, pp. 94\,097--94\,129.

\bibitem{he2016deep}
K.~He, X.~Zhang, S.~Ren, and J.~Sun, ``Deep residual learning for image recognition,'' in \emph{Proceedings of the IEEE conference on computer vision and pattern recognition}, 2016, pp. 770--778.

\bibitem{8099726}
G.~Huang, Z.~Liu, L.~Van Der~Maaten, and K.~Q. Weinberger, ``Densely connected convolutional networks,'' in \emph{2017 IEEE Conference on Computer Vision and Pattern Recognition (CVPR)}, 2017, pp. 2261--2269.

\bibitem{Chung2025}
M.~Chung, J.~B. Won, G.~Kim, Y.~Kim, and U.~Ozbulak, ``Evaluating visual explanations of attention maps for transformer-based medical imaging,'' in \emph{Medical Image Computing and Computer Assisted Intervention – MICCAI 2024 Workshops}, 2025, pp. 110--120.

\end{thebibliography}
\end{document}